\pdfoutput=1
\documentclass[letterpaper,twocolumn,10pt]{article}
\usepackage{usenix2019_v3}

\usepackage{amsmath,amssymb,bm}
\usepackage{booktabs}
\usepackage{subcaption}
\usepackage{adjustbox}
\usepackage{makecell}
\usepackage{multirow}
\usepackage{colortbl}
\usepackage{tikz}
\usepackage{pifont}
\usepackage{enumitem}

\renewcommand{\check}[1]{#1}

\newcommand{\yp}[1]{#1}
\newcommand{\PHB}[1]{\noindent\textbf{#1}\hspace{.5em}}
\newcommand{\PHM}[1]{\vspace{.25em} \noindent\textbf{#1}\hspace{.5em}}
\newcommand{\YPHM}[1]{%
  \par\smallskip
  \noindent\textbf{#1}\hspace{.5em}%
}
\newcommand{\observation}[2]{%
\vspace{2.5pt}\noindent\textbf{Observation #1: #2}\phantomsection\par\nobreak}
\makeatletter
\g@addto@macro\normalsize{%
  \setlength\abovedisplayskip{4pt plus 1pt minus 1pt}%
  \setlength\belowdisplayskip{4pt plus 1pt minus 1pt}%
  \setlength\abovedisplayshortskip{2pt plus 1pt minus 1pt}%
  \setlength\belowdisplayshortskip{2pt plus 1pt minus 1pt}%
}
\makeatother
\graphicspath{{figures/}}
\ifdefined\pdfobjcompresslevel
\fi

\newcommand{\system}{\textsc{PD-Flow}}
\newcommand*\circled[1]{\tikz[baseline=(char.base)]{
    \node[shape=circle,draw,fill=black,text=white,inner sep=1pt] (char) {#1};}}

\definecolor{holobiontgray}{gray}{0.94}
\definecolor{pred}{RGB}{198,83,74}
\definecolor{pgreen}{RGB}{25,168,153}
\definecolor{ired}{RGB}{153,0,1}
\definecolor{figred}{RGB}{176,18,44}

\title{\Large \bf \system{}: Turning Parallel Dataflows into Kernel Holobionts for Unified Multimodal Model Training}

\author{
{\rm Peng Yu$^{1,2,*,\dagger}$, Yuankai Fan$^{2,*}$, Junxiao Gao$^{2}$, Tian Li$^{2}$,}\\[0.25em]
{\rm Bihuan Chen$^{1}$, Jiawei Shao$^{2}$, Yin Chen$^{2}$}\\[0.6em]
{\normalsize $^{1}$College of Computer Science and Artificial Intelligence, Fudan University}\\
{\normalsize $^{2}$Institute of Artificial Intelligence (TeleAI), China Telecom}
}
\newcommand{\authorfootnotes}{%
  \begingroup
  \renewcommand\thefootnote{\fnsymbol{footnote}}%
  \footnotetext[1]{Equal contribution.}%
  \footnotetext[2]{Work done during an internship at TeleAI.}%
  \endgroup
}

\begin{document}

\maketitle
\ifdefined\authorfootnotes\authorfootnotes\fi

\begin{abstract}
Unified multimodal models (UMMs) integrate multimodal understanding and generation within a single architecture. Their dual-stream designs expose opportunities for concurrent execution that existing training systems do not exploit: heterogeneous kernels from different streams are data-independent and stress complementary hardware. However, exploiting this potential remains challenging because existing concurrency methods often operate at a coarse granularity without accounting for kernel heterogeneity, leading to negative outcomes.

We present \system{}, a compiler and runtime system that automatically transforms data-independent kernels into optimized co-executed pairs for efficient UMM training.
Inspired by ecological symbiosis, \system{} introduces the \emph{holobiont} abstraction, which specifies kernel co-execution configurations that adapt to changing training workloads.
\system{} treats the holobiont as a first-class modeling unit and adopts a fine-grained approach spanning three hierarchical levels: \emph{intra-SM}, capturing compute--memory pipeline overlap within individual streaming multiprocessors (SMs); \emph{inter-SM}, capturing cache hierarchy effects; and \emph{cross-device}, modeling distributed communication to hide latency. 
\system{} enables automatic kernel co-execution with minimal developer effort while preserving the usability of existing training frameworks.
Integrated into Megatron-LM and evaluated on five popular UMMs, \system{} achieves an average end-to-end speedup of \textbf{1.26$\times$} (up to 1.53$\times$) over sequential execution and \textbf{1.18$\times$} (up to 1.41$\times$) over the best of three recent kernel co-execution methods.
\end{abstract}

\section{Introduction}
Recent advances in large language models (LLMs) have enabled the development of multimodal LLMs (MLLMs), expanding model capabilities from text modeling to image/video perception and semantic reasoning~\cite{radford2021clip,bai2025qwen25vl}. Meanwhile, diffusion-based generative models, especially diffusion transformers (DiTs), have become the dominant paradigm for high-fidelity visual generation~\cite{peebles2023dit,wan2025wan}. Despite their successes, these two lines remain architecturally separate, limiting opportunities for sharing capabilities. 
This divide has motivated the emergence of unified multimodal models (UMMs), which unify multimodal \emph{understanding} with \emph{generation} within a single model~\cite{fu2026lance,han2025tv2tv,zhao2026qwenimage2,wu2025qwenimage,wei2025univideo}, enabling applications ranging from controllable content creation~\cite{brooks2023instructpix2pix,molad2023dreamix,polyak2024moviegen} to dynamic scene simulation for world modeling~\cite{brooks2024videoworldsimulators,bruce2024genie,yu2025gamefactory}.

\begin{figure}[t]
    \centering
    \begin{subfigure}[t]{0.66\linewidth}
        \centering
        \vspace{0pt}
        \includegraphics[width=\linewidth]{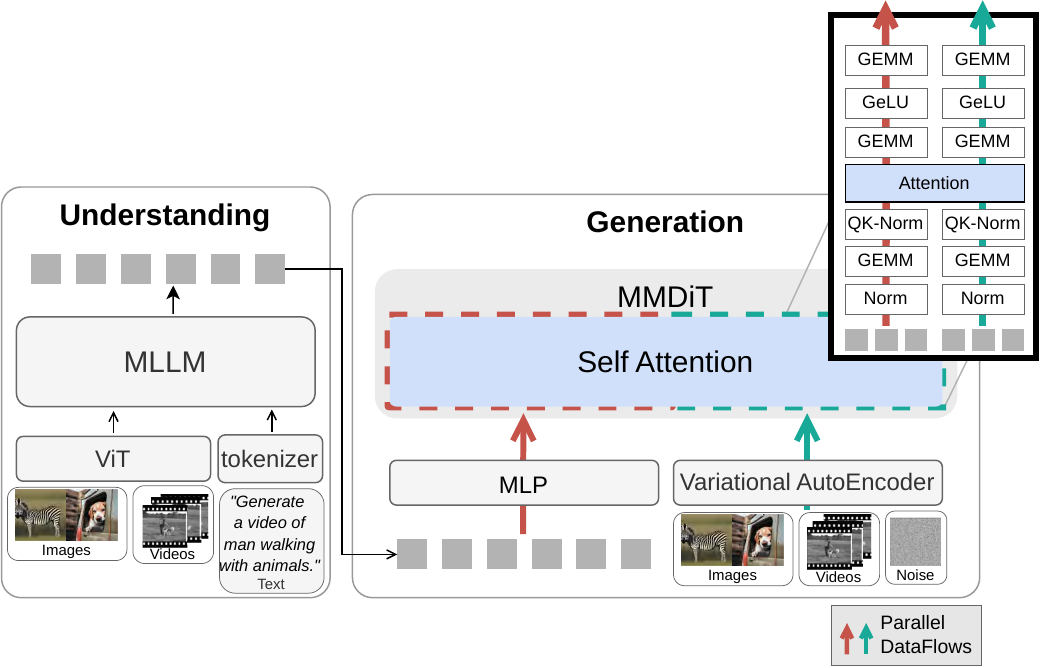}
        \caption{UniVideo~\cite{wei2025univideo}}
        \label{fig:univideo}
    \end{subfigure}
    \hspace{0.005\linewidth}
    \begin{subfigure}[t]{0.31\linewidth}
        \centering
        \vspace{10pt}
        \includegraphics[width=\linewidth]{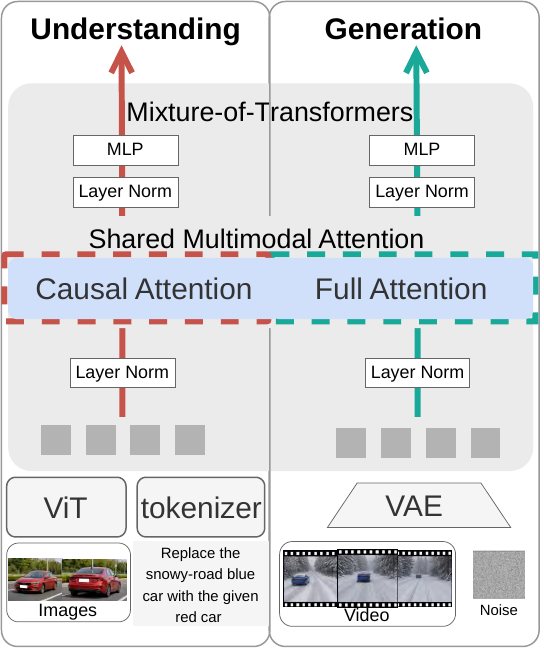}
        \vspace{-7pt}
        \caption{Cosmos3~\cite{nvidia2026cosmos3}}
        \label{fig:cosmos3}

    \end{subfigure}
    \vspace{-2mm}
    \caption{Two representative UMMs~\cite{wei2025univideo, nvidia2026cosmos3} with parallel dataflows for understanding ($\textcolor{pred}{\boldsymbol{\uparrow}}$) and generation ($\textcolor{pgreen}{\boldsymbol{\uparrow}}$). The \emph{zoom-in inset} in (a) shows how two streams evolve through separate operators before converging in a joint attention.
    }
    \label{fig:umm}
    \label{fig:op_complementarity}
\end{figure}

To realize this unification, UMMs often adopt a dual-stream design, also described as a dual-tower structure~\cite{wei2025univideo,kong2024hunyuanvideo,nvidia2026cosmos3}, where these two pillars, i.e., understanding and generation, form two tightly coupled streams, as illustrated in~\autoref{fig:umm}: UniVideo~\cite{wei2025univideo} combines MLLM-based conditions (left) with generation latents in a multimodal DiT (MMDiT, right), while Cosmos3~\cite{nvidia2026cosmos3} starts from a shared vision-language model and bifurcates into an auto-regressive understanding stream (left) and a diffusion generation stream (right). Despite these architectural differences, they share a common execution pattern, which we term \textbf{parallel dataflows} ($\textcolor{pred}{\boldsymbol{\uparrow}}\textcolor{pgreen}{\boldsymbol{\uparrow}}$): two streams evolve through separate dataflow-local operators, and interaction occurs crossing streams only at dedicated fusion points (e.g., Joint Attention operations).

 We argue that this parallel-dataflow pattern creates a system opportunity: around each fusion point, operators from different streams have \emph{no data dependencies}, and they often exhibit complementary hardware characteristics, as matrix-based operations primarily use tensor cores, whereas normalization and element-wise operators stress DRAM bandwidth. This combination exposes a potential for \emph{concurrent execution} (co-execution) to run such heterogeneous kernels\footnote{An operator runs as one GPU kernel unless it is fused; we use the two terms interchangeably for unfused execution.} across dataflows for performance improvement~\cite{kernel-fusion10, HFUSE:CGO:2022}. 

\begin{figure}[!ht]
    \centering
    \includegraphics[width=.85\linewidth]{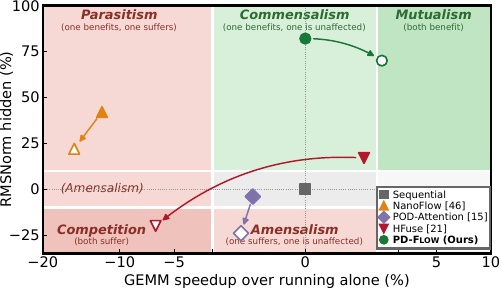}
    \vspace{-2mm}
    \caption{Concurrency dilemma in co-executing heterogeneous kernels (GEMM and RMSNorm), illustrated via \emph{ecological analogies}: existing methods harm one kernel or both (highlighted in \textcolor{ired}{\textbf{red}} regions), whereas ours harms neither. Filled and hollow markers denote smaller and larger workloads in UniVideo training, and arrows indicate the transitions.}
    \label{fig:holobiont-teaser}
\end{figure}

\noindent\textbf{The Concurrency Dilemma}. Unfortunately, realizing this potential in practice is far from straightforward. We observe that heterogeneous kernel co-execution under existing methods~\cite{POD:ASPLOS:2025, nanoflow, HFUSE:CGO:2022} often degrades performance. This behavior parallels \emph{ecological symbiosis}~\cite{douglas2010symbiotic}, where coexistence does not necessarily yield mutual benefits.
We term this tension the concurrency dilemma, illustrated in~\autoref{fig:holobiont-teaser}: 
co-execution may harm one kernel while leaving the other unaffected (i.e., amensalism), benefit one kernel at the expense of the other (i.e., parasitism), or harm both kernels (i.e., competition). Moreover, these outcomes depend on the workload: the same kernel pair exhibits different interactions as UMM training workloads vary from hundreds to over 100K tokens (see \S\ref{sec:motivation}).
\emph{Escaping the dilemma thus requires a concurrency mechanism that controls how the kernel pair co-lives at a fine grain and adapts this choice as the workload changes to enable beneficial co-execution}.

\noindent\textbf{\system{}}. In this paper, we present \system{}, a compiler and runtime system that enables high-performance co-execution of heterogeneous kernels across parallel dataflows for efficient UMM training.
\system{} adopts the \textbf{holobiont} abstraction, a basic unit of execution that pairs a resource-dominant \emph{host} kernel with a complementary \emph{symbiont} kernel and specifies how, and with what configuration, they co-execute (\S\ref{4.1}). 
Treating each holobiont as a first-class modeling unit, \system{} applies fine-grained auto-tuning to optimize co-execution between data-independent kernels and promote beneficial symbiosis.

Building on this abstraction, \system{} implements a source-to-source compiler that automatically discovers candidate holobionts, lowers them into specialized co-execution kernels, and adaptively selects their co-execution paradigm and configuration as workload changes (\S\ref{4.2}). 
To guide these decisions, \system{} analytically models holobiont execution at three hierarchical levels: \emph{intra-SM}, capturing overlap between compute and memory pipelines within individual streaming multiprocessors (SMs); \emph{inter-SM}, capturing cache hierarchy effects; and \emph{cross-device}, capturing distributed communication (\S\ref{sec:design-kernels}).
\system{} enables end-to-end kernel co-execution with minimal developer effort: users can register it as a \texttt{torch.compile} backend with just a few lines of code, and it automatically turns the data-independent kernels across parallel dataflows into beneficial holobionts throughout training (\S\ref{sec:impl}).

We integrate \system{} into the training framework Megatron-LM~\cite{Shoeybi2019MegatronLM} and evaluate it on five popular UMMs: UniVideo~\cite{wei2025univideo}, QwenImage~\cite{wu2025qwenimage}, and Cosmos3 at three scales~\cite{nvidia2026cosmos3}. We compare its performance with sequential execution and three kernel co-execution methods: NanoFlow~\cite{nanoflow}, POD-Attention~\cite{POD:ASPLOS:2025}, and HFuse~\cite{HFUSE:CGO:2022}. The results show that, under realistic training scenarios, \system{} achieves speedups of up to \textbf{1.53$\times$}, \textbf{1.41$\times$}, \textbf{1.41$\times$}, and \textbf{1.59$\times$} over these baselines, respectively.

In summary, this work makes the following contributions:
\begin{itemize}
    \item Drawing on the analogy between kernel co-execution and ecological symbiosis, we introduce the holobiont abstraction as an execution unit that coordinates heterogeneous kernels in UMMs for beneficial co-execution.
    
    \item We propose \system{}, a compiler and runtime system that enables efficient UMM training by analytically modeling how a holobiont executes from three hierarchical levels (intra-SM, inter-SM, and cross-device).
    
    Evaluation on a diverse set of workloads and UMMs of various architectures and scales shows that \system{} consistently outperforms sequential execution and existing co-execution methods across parallel configurations.

    \item We implement a source-to-source compiler that automatically discovers data-independent kernel pairs and lowers them into optimized co-executed kernels, delivering performance gains with minimal developer effort while preserving the usability of existing training frameworks.
\end{itemize}

\section{Background}
\subsection{Unified Multimodal Models for Understanding and Generation}
Unified multimodal models aim to build a single architecture capable of both understanding and generating data across multiple modalities. These models are designed to process diverse forms of input (e.g., text, image, video, audio) and produce outputs in one or more modalities in a unified manner. A typical unified multimodal framework can be abstracted into three core components: modality-specific encoders that project different input modalities into a representation space; a modality-fusion backbone that integrates information from multiple modalities and enables cross-modal reasoning; and modality-specific decoders that generate output in the desired modality (e.g., text generation or image synthesis).

\subsection{GPU Programming Model}
On GPUs, computations are organized as kernels, each representing a function executed concurrently across many cores in a single-program, multiple-data fashion. A kernel launches a grid of \emph{cooperative thread arrays} (CTAs)~\cite{nvidia2024ptx}, which the GPU places on its SMs.
Each CTA is partitioned into \emph{warps} (typically consisting of 32 threads), and the threads within a warp execute in lockstep. 
Each thread has a private register file, while threads within the same block cooperate through shared memory (SMEM) for data exchange and collective operations.
At the SM level, the ratio of a kernel's resident warps to the maximum number of resident warps supported by the SM is called \emph{occupancy}, which reflects the thread-level parallelism available for hiding execution latency.

\PHB{Low Occupancy in Modern Kernels.} Occupancy is constrained by each CTA's demand for \emph{on-chip resources}, including registers, SMEM, and tensor memory (TMEM, on supported architectures).
To approach peak hardware performance, modern GPU kernels often maximize on-chip resource utilization, at the expense of occupancy. 
For example, CUTLASS Hopper GEMMs~\cite{thakkar2023cutlass} and FlashAttention-3~\cite{shah2024flashattention3} consume 98--100\% of SM registers (up to 89\% of its SMEM capacity), allowing only 12--16 resident warps out of 64 possible warp slots. This forces a ``\emph{one-resident-CTA-per-SM}'' regime with only 19--25\% occupancy. 

\begin{figure}[t]
  \centering
  \includegraphics[width=\linewidth]{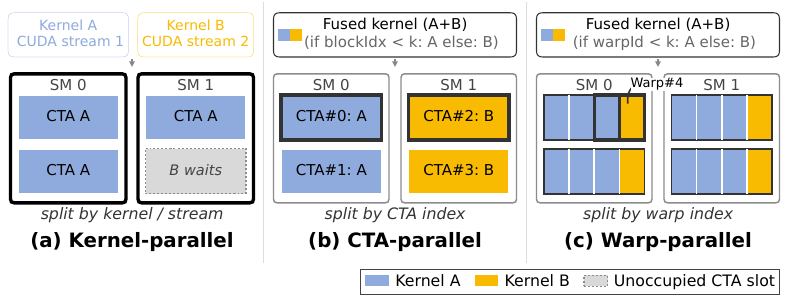}
  \vspace{-6mm}
  \caption{Three granularities of concurrent GPU execution: (a) executing separate kernels concurrently, and (b, c) fusion of both operators into a single kernel.}
  \label{fig:concurrency-modes}
  \vspace{0mm}
\end{figure}

\subsection{Granularities of Concurrent Execution}\label{sec:granularity}
GPU workloads can exploit concurrency at multiple levels of the execution hierarchy. Depending on how operations are mapped to GPU resources, existing mechanisms fall into three granularities, from coarse to fine (see~\autoref{fig:concurrency-modes}).

\begin{itemize}[leftmargin=*]
    \item \textbf{Kernel-parallel} launches separate kernels on different CUDA streams, letting the hardware dynamically dispatch their CTAs as SM resources become free. Placement remains hardware-controlled: if one kernel's CTAs exhaust an SM's resources, the other's must wait until sufficient resources are released. Such parallelism thus guarantees neither temporal overlap nor SM-level co-location.

    \item \textbf{CTA-parallel} fuses both operators into a single kernel and assigns CTAs to each by CTA index. It preserves dynamic CTA dispatch while letting software control the number and index ordering of CTAs assigned to each. However, the shared configuration imposes uniform resource allocations sized for the more demanding operator, while the hardware still determines which CTAs share an SM.

    \item \textbf{Warp-parallel} partitions each CTA by warp index, assigning one warp group to each operator. Because all warps in a CTA reside on the same SM, co-location is guaranteed. However, the partition is fixed at kernel construction; all threads receive the same register budget, and the CTA retires only after its slowest warp group finishes. Workload imbalance therefore leaves completed warp groups idle while their resources remain allocated.\footnote{Prior work~\cite{POD:ASPLOS:2025} may consider a finer-grained intra-thread concurrency. However, synchronization barriers limit instruction overlap and easily undermine its performance benefits; we exclude this granularity in this paper.}

\end{itemize}

\section{Motivation}\label{sec:motivation}
\begin{figure}[t]
    \centering
    \begin{minipage}[t]{0.68\columnwidth}
        \vspace{0pt}
        \centering
        \captionsetup{type=figure,font=small,justification=raggedright,singlelinecheck=false,margin={4pt,1pt},skip=3pt}
        \includegraphics[width=\linewidth]{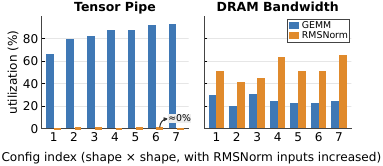}
        \caption{Example of resource utilization discrepancies across seven cases sampled from the UniVideo training data.}
        \label{fig:unit-util}
    \end{minipage}%
    \begin{minipage}[t]{0.32\columnwidth}
        \vspace{0pt}
        \centering
        \captionsetup{type=figure,font=small,justification=raggedright,singlelinecheck=false,margin=0pt}
        \parbox[b][\dimexpr1.15in-5mm\relax][b]{\linewidth}{\includegraphics[width=\linewidth]{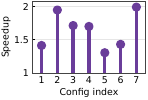}}
        \vspace{-6.5mm}
        \par\noindent\makebox[\linewidth][l]{\hspace*{4mm}%
            \begin{minipage}[t]{\dimexpr\linewidth-4pt\relax}
                \captionsetup{margin=0pt}
                \caption{Upper bound on speedup via co-execution.}
                \label{fig:ideal-speedup}
            \end{minipage}%
        }
    \end{minipage}
\end{figure}

To characterize the inefficiency of existing UMM training, we conduct a microbenchmark of two representative UMMs (i.e., UniVideo~\cite{wei2025univideo} and QwenImage~\cite{wu2025qwenimage}) using their respective training data configurations on an NVIDIA H100 (80GB) node. We identify four key observations that show the mismatch between UMM workloads and existing kernel implementations, motivating the design of \system{}.

\observation{1}{Parallel dataflows leave complementary resources idle when executing heterogeneous operators.}
In a UMM parallel dataflow (\autoref{fig:op_complementarity}), each stream typically runs its own sequence of heterogeneous kernels, such as normalization, matrix multiplication, positional embedding, and activation, interleaving memory-bound and compute-bound operations.
Here, we take the GEMM-RMSNorm kernel pair as representative\footnote{We use this pair as a running example throughout the paper.}, and profile seven cases spanning the input shapes of UniVideo training in~\autoref{fig:unit-util}: the GEMM keeps the tensor pipes 66--93\% busy but draws only 20--31\% of DRAM bandwidth, while the RMSNorm issues no tensor-core work and streams rows at 42--66\% of DRAM bandwidth. 

These differences in resource demand offer opportunities for complementary resource utilization~\cite{AITrinity26,chen26}. Indeed, as indicated in~\autoref{fig:ideal-speedup}, an ideal co-execution can hide the lightweight operator (i.e., RMSNorm in this example) behind the heavyweight one, thus theoretically achieving $1.3$--$2.0\times$ speedup. 

\observation{2}{Existing concurrency methods fail on heterogeneous kernels and produce detrimental symbioses.}\label{sec:obs-fusion-design}

\begin{figure}[t]
    \centering
    \includegraphics[width=\linewidth]{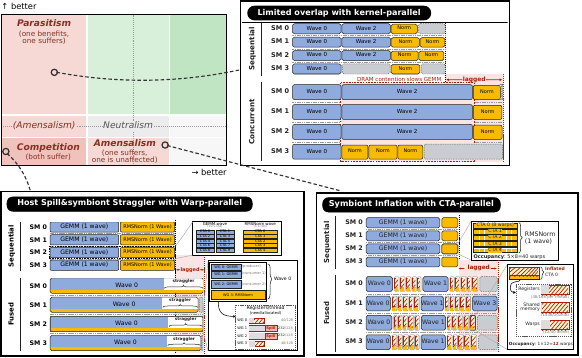}
    \vspace{-6mm}
    \caption{\textbf{A closer look} at the negative outcomes in~\autoref{fig:holobiont-teaser}: GEMM slowdown from \yp{DRAM contention} (parasitism), RMSNorm's forced low-occupancy (amensalism), and GEMM register spilling with RMSNorm stragglers (competition).}
    \label{fig:map}
\end{figure}

Although the complementary resource demands suggest large potential speedups, existing methods fail to realize these gains and instead produce detrimental symbioses (see~\autoref{fig:holobiont-teaser}).
\autoref{fig:map} takes a closer look at these detrimental outcomes, illustrating how resource allocation and scheduling under existing mechanisms give rise to each relationship.

\noindent\emph{Parasitism (one benefits, one suffers).} In NanoFlow~\cite{nanoflow}, a representative kernel-parallel concurrency, launching the operator pair on separate CUDA streams hides the RMSNorm at the expense of the GEMM (\autoref{fig:map}, top right): (1) \emph{Hardware-controlled placement.} The hardware scheduler admits an RMSNorm CTA to an SM only after the resident GEMM CTA completes, so the two operators overlap solely at the tail (gray regions in~\autoref{fig:concurrency-modes}(a)). (2) \emph{DRAM contention.} The RMSNorm CTAs admitted in this tail contend with the remaining GEMM wave for DRAM bandwidth and slow the GEMM instead.

\noindent\emph{Amensalism (one suffers, one is unaffected).} In POD-Attention~\cite{POD:ASPLOS:2025}, a representative CTA-parallel concurrency, fusing the operator pair suffers from an inherited resource envelope and serialized interleaving (\autoref{fig:map}, bottom right). (1) \emph{Inherited envelope.} The fused kernel is launched with the greater demand of the two operators, so the RMSNorm inherits the GEMM's 168 registers per thread and 202\,KiB of shared memory despite using only 48 registers and 144\,B. This oversized envelope reduces RMSNorm occupancy from 40 warps in standalone execution to 12 warps, slowing it down. (2) \emph{Serialized interleaving.} The high register and shared-memory demand of the GEMM limits each SM to one resident CTA, so the round-robin scheduling of POD-Attention, which interleaves the two operators by their workload ratio, degenerates into time slicing between them and never overlaps the two operators on their complementary resources.

\noindent\emph{Competition (both suffer).} In HFuse~\cite{HFUSE:CGO:2022}, a representative warp-parallel concurrency, fusing the operator pair guarantees co-residency but suffers from a uniform register budget and a static warp partition (\autoref{fig:map}, bottom left). (1) \emph{Uniform register budget.} HFuse grants every warp of the fused kernel the same 128 registers per thread, so the GEMM consumer warps that need 232 spill and slow down the GEMM while the RMSNorm warps use only \yp{48}. (2) \emph{Static partition.} Each operator is bound to a fixed range of warps, so the operator with more remaining work becomes a straggler while the warps of the other operator already sit idle.

\begin{figure}[t]
    \centering
    \nocite{wu2025qwenimage,nvidia2026cosmos3}
    \begin{minipage}[t]{0.495\columnwidth}
        \vspace{0pt}
        \centering
        \makebox[\linewidth][c]{\hspace*{-1.5mm}\includegraphics[width=0.92\linewidth]{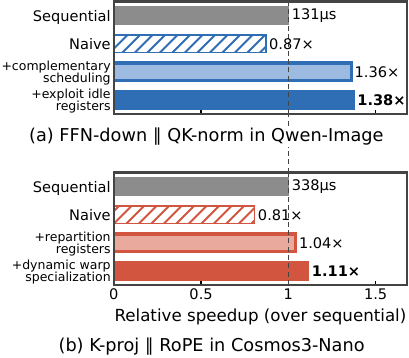}\hspace*{1.5mm}}
        \captionsetup{font=footnotesize,skip=3.5pt,justification=raggedright,singlelinecheck=false,margin=0pt}
        \caption{Different fine-grained co-executions gain speedups over two distinct kernel pairs: (a) CTA-parallel tuning; (b) warp-parallel tuning.}
        \label{fig:fine-potential}
    \end{minipage}\hfill%
    \begin{minipage}[t]{0.495\columnwidth}
        \vspace{0pt}
        \centering
        \includegraphics[width=\linewidth]{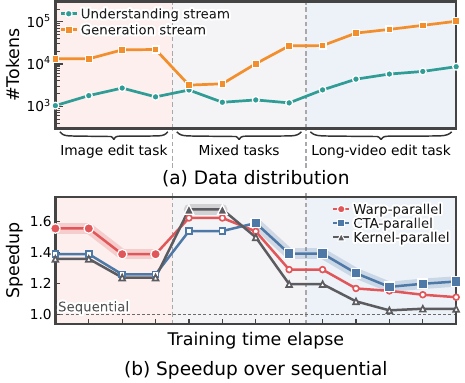}%
        \par\vspace{3pt}\nointerlineskip\noindent\makebox[\linewidth][l]{\hspace*{1.5mm}%
            \begin{minipage}[t]{\linewidth}
                \captionsetup{font=footnotesize,skip=2pt,justification=raggedright,singlelinecheck=false,margin=0pt}
                \vspace{-.5mm}
                \caption{``Optimal-tuned'' solutions vary across Cosmos3-Edge training: (a) input token distribution; (b) speedups achieved with best configs.}
                \label{fig:train-iter}
            \end{minipage}%
        }
    \end{minipage}
\end{figure}

\observation{3}{A commensal symbiosis is attainable with fine-grained control of how the pair co-lives.}
While current methods fail to concurrently execute heterogeneous kernels, we posit that these issues can be addressed by controlling co-execution at a finer grain: resource-aware SM orchestration, inherited-resource exploitation, dynamic partitioning of static resources, and tail work stealing. \autoref{fig:fine-potential} presents such fine-grained versions of CTA- and warp-parallel execution: a naive CTA-parallel fusion runs at $0.87\times$ of sequential execution, whereas complementary scheduling brings the pair to $1.36\times$ and exploiting idle registers to $1.38\times$; a naive warp-parallel fusion likewise runs at $0.81\times$, whereas repartitioning registers and dynamic warp specialization raise it to $1.04\times$ and $1.11\times$. With these controls, concurrent execution can obtain the expected speedup on these pairs, demonstrating its potential (see \S\ref{sec:design-kernels}).

\observation{4}{The best form of kernel symbiosis shifts with training dynamics.}\label{sec:observation}
Measured with the fused kernels optimized as in \S\ref{sec:design-kernels}, the fastest granularity follows the workload of each training step, and the training data of a UMM spans tasks as different as image and video generation, whose streams carry very different token counts from step to step (\autoref{fig:train-iter}). On image editing, whose generation stream carries 13,320 to 22,140 tokens, warp-parallel fusion wins every step, whereas on editing of full-length videos, with 27,360 to 102,960 tokens, CTA-parallel fusion wins every step, and in between, on steps of several tasks with 3,180 to 27,000 tokens, the winner changes from one step to the next. The concurrency of the two operators must therefore adapt to the workload of each step rather than fix one granularity in advance.

\section{Overview: The \system{} Compiler}\label{sec:overview}
\subsection{Holobiont in \system{}}\label{4.1}
\noindent\textsc{Definition} 1. \textbf{(Holobiont)} \textit{A} holobiont \textit{is a unit of concurrent execution consisting of a resource-dominant host kernel and a complementary symbiont kernel\footnote{A holobiont can host several symbionts, up to a \emph{mega-kernel}~\cite{mpk26}. To keep the analytical model (\S\ref{sec:design-kernels}) tractable, this work studies one host and one symbiont, leaving multiple symbionts to future work.} with no mutual data dependency. Each} holobiont \textit{specifies the granularity at which it co-executes on the GPU and the fine-grained configuration for each kernel required for execution.}

The definition maps the observations (\S\ref{sec:motivation}) onto what a holobiont specifies: the host--symbiont pair captures the complementary demands of Observation~1. Its granularity is one of the three paradigms of \S\ref{sec:granularity}, and the configuration holds the fine-grained controls (Observation~3), such as the CTA schedule, the use of inherited registers, and the warp split.

\noindent\textbf{Problem Formulation}.
At training step $t$, the token counts of dataflows fix the workload $W_t$ (tensor shapes) of a holobiont. Given the static resources $\mathcal{K}$ of its two kernels (e.g., threads) and the GPU resources $\mathcal{H}$, \system{} selects a paradigm $m \in \mathcal{M} = \{\text{kernel-}, \text{CTA-}, \text{warp-parallel}\}$ and a configuration $\theta \in \Theta_m(\mathcal{K}, \mathcal{H})$ that minimizes its completion time:
\begin{equation}
(m_t^{*}, \theta_t^{*}) = \operatorname*{arg\,min}_{m \in \mathcal{M},\ \theta \in \Theta_m(\mathcal{K}, \mathcal{H})} T\bigl(m, \theta \mid W_t, \mathcal{K}, \mathcal{H}\bigr).
\label{eq:problem}
\end{equation}
Since the best paradigm shifts across steps (Observation~4), \system{} solves Eq.~\eqref{eq:problem} at every step in two levels: a \emph{closed-form rule} decides between kernel-parallel execution and fusion, and the model of \S\ref{sec:design-kernels} selects the fused paradigm and $\theta$; both levels are refined online (\S\ref{sec:design-runtime}).

\noindent\textbf{Closed-form Rule.} By Little's law~\cite{little1961}, a kernel runs at
\begin{equation}
\min\Bigl(\frac{1}{c_i},\ \frac{d_i}{\ell(\eta)}\Bigr),\label{eq:rate}
\end{equation}
where $c_i$ is its compute time per byte loaded, $d_i$ its bytes in flight per SM, and $\ell(\eta)$ its memory latency, which rises with the \emph{effective load} $\eta$\footnote{We model effective load as \yp{the bytes in flight at} each memory level rather than raw SM-issued traffic, accounting for \emph{uncertainties} in request coalescing (e.g., L1.5/LRC) and cache behavior (e.g., L2 hits).}.
Typically, a host kernel is compute-bound (e.g., a GEMM or attention), whereas a symbiont is a latency-bound row-wise operator (e.g., RMSNorm or SwiGLU) that processes each token's hidden vector (a row) independently.
Let $n=T_{\mathrm{sym}}/T_{\mathrm{host}}$ be the ratio of their standalone execution times. 
Paradigm $m$ hides up to $H_m$ of $n$ behind the host at a co-residency cost $\epsilon_m$ and exposes the rest at a slope $s_m$, so its completion time $T_m$ (normalized by $T_{\mathrm{host}}$) is:
\begin{equation}
\frac{T_m}{T_{\mathrm{host}}}=1+\epsilon_m\min(n,H_m)+s_m\,(n-H_m)^{+}.\label{eq:hiding}
\end{equation}
\check{}{Kernel-parallel execution overlaps the two only in the idle share $q$ of the host's last wave ($H_m=q$, $\epsilon_m=0$, $s_m=1$).
Fusion co-locates them from the first wave ($H_m>q$), but the inherited envelope lowers the symbiont's occupancy and, by Eq.~\eqref{eq:rate}, slows its exposed part by $s_m=d_{\mathrm{alone}}/d_m$ (Observation~2). Comparing the two by Eq.~\eqref{eq:hiding} gives the rule:}
\begin{equation}
\text{Fusion} \iff \frac{q}{1-\epsilon_m}<n<H_m+\frac{(1-\epsilon_m)H_m-q}{s_m-1}.\label{eq:paradigm}
\end{equation}

\begin{figure}[t]
    \centering
    \includegraphics[width=\columnwidth]{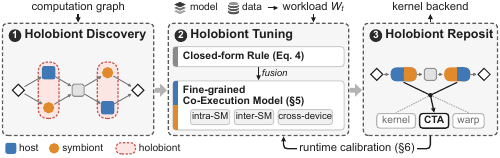}
    \vspace{-6mm}
    \caption{Overview of \system{}.}
    \label{fig:overview}
    \vspace{4mm}
\end{figure}

\subsection{Training UMMs with \system{}}\label{4.2}
\system{} runs in the optimization layer of the training framework as a compiler backend: it takes the captured computation graph through three stages (\autoref{fig:overview}) and returns a rewritten graph whose fused nodes dispatch to co-execution kernels.

\noindent\circled{1}~\textbf{Holobiont Discovery.} Given the captured computation graph of a UMM, \system{} identifies kernel pairs from parallel dataflows that share no data dependency. 
Merging one pair can create dependencies that rule out other candidates, so \system{} runs a pruned depth-first search guided by operator types to maximize the number of pairs.

\noindent\circled{2}~\textbf{Holobiont Tuning.} For each discovered holobiont, \system{} selects kernel-parallel execution or fusion via Eq.~\eqref{eq:paradigm}; for fusion, it then tunes the paradigm and configuration with a fine-grained co-execution model covering intra-SM, inter-SM, and cross-device levels (\S\ref{sec:design-kernels}).

\noindent\circled{3}~\textbf{Holobiont Reposit.} \system{} then rewrites the computation graph, merging each holobiont into a single node, reordering independent operators, and rewiring edges in topological order to preserve semantics. At runtime, each holobiont node evaluates the analytical model to dispatch the best precompiled kernel as the workload changes (\S\ref{sec:impl}).
\section{Fine-grained Co-Execution Model}\label{sec:design-kernels}
\begin{figure}[t]
    \centering
    \includegraphics[width=\linewidth]{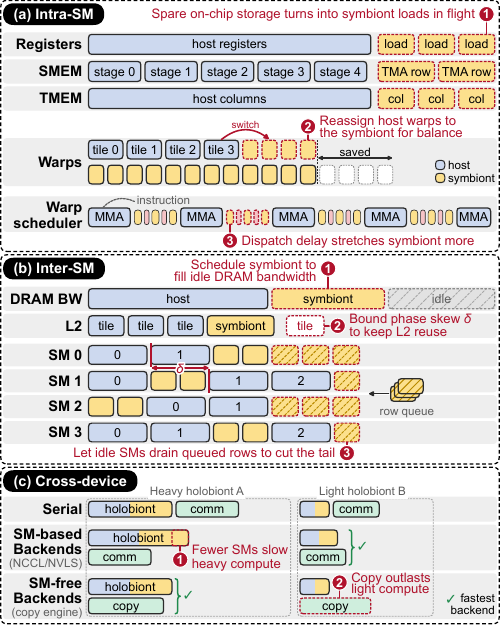}
    \vspace{-6mm}
    \caption{Fine-grained modeling with \textbf{\textcolor{figred}{our findings}}.}
    \label{fig:findings}
\end{figure}

\system{} treats the holobiont as the first-class modeling unit. 
\system{} predicts the completion time of each candidate $(m,\theta)$ in Eq.~\eqref{eq:problem} with a fine-grained analytical model, grounded in first principles and calibrated with per-GPU microbenchmarks.
It follows the execution of the holobiont across three levels: \emph{intra-SM} interactions (on-chip storage occupation, warp specialization, and \yp{co-residence contention}), \emph{inter-SM} coordination (waves, thread block scheduling, and cache traffic), and \emph{cross-device} execution (backend selection and compute--communication overlap) (\autoref{fig:findings}).

\subsection{Intra-SM: Exploit, Partition and Contend}\label{sec:design-intra}
A holobiont is characterized by its host and symbiont operations, their resource demands in bytes and FLOPs, and their instruction order. Accordingly, we analyze single-SM execution along three dimensions: on-chip storage exploitation (\S\ref{sec:intra-exploit}), dynamic warp specialization (\S\ref{sec:intra-partition}), and \yp{co-residence contention} (\S\ref{sec:intra-contend}).

\begin{figure*}[t]
    \centering
    \includegraphics[width=\textwidth]{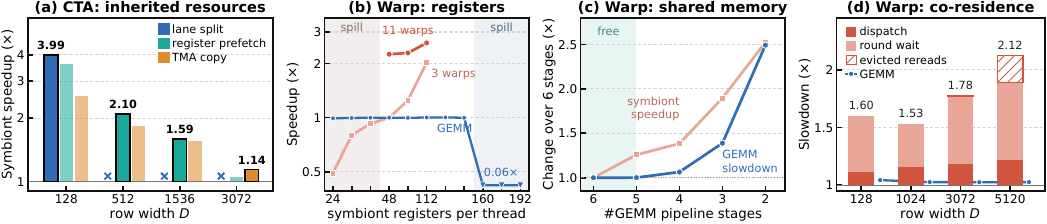}
    \vspace{-6mm}
    \caption{(a) CTA-parallel: inherited resources turned into bytes in flight; outlined: the fastest way at each row width; $\times$: not applicable. (b) Warp-parallel: registers repartitioned between the GEMM's consumers and the symbiont kernel, beside a persistent ping-pong GEMM with $128\times128\times64$ tiles; shaded: spills; triangles: off the axis. (c) Warp-parallel: the GEMM's pipeline stages traded for shared memory of the symbiont kernel. (d) Warp-parallel: the slowdown each kernel pays when co-resident, the symbiont kernel's split into the terms of Eq.~\eqref{eq:coresidence}.}
    \label{fig:intra}
\end{figure*}

\subsubsection{Saturating On-Chip Storage Resources}\label{sec:intra-exploit}
On-chip storage provides fast scratchpad space for intermediate results. 
Existing approaches allocate it statically to each operator (host and symbiont) according to the concurrency paradigm, which leaves much of it misallocated or idle, particularly on the symbiont side: \check{under CTA-parallel execution, the symbiont inherits the host's resource envelope but runs far fewer warps per SM than standalone, whereas under warp-parallel, a static resource budget makes both operators suffer (\autoref{fig:map}).} 
How can \system{} exploit on-chip storage to maximize the symbiont's bytes in flight?

\noindent\textbf{Modeling}. A symbiont runs as fast as its bytes in flight $d$, which on-chip storage must hold.  
A row reads $q_v$ bytes from each memory level $v$ at latency $\ell_v(\eta)$, giving per-row time
\begin{gather}
\begin{gathered}
t_{\mathrm{row}}=\sum_{v}\frac{q_v\,\ell_v(\eta)}{d_{\mathrm{sym}}}+\frac{c_{\mathrm{row}}}{N_{\mathrm{warp}}},\\
d_{\mathrm{sym}}=\underbrace{N_{\mathrm{warp}}N_{\mathrm{lane}}N_{\mathrm{load}}\,s_{\mathrm{ld}}}_{\text{registers}}+\underbrace{d_{\mathrm{smem}}}_{\text{SMEM}}+\underbrace{d_{\mathrm{tmem}}}_{\text{TMEM}},
\end{gathered}\label{eq:row-rate}\\
d_{\mathrm{host},k}\oplus d_{\mathrm{sym},k}\le C_k,\qquad k\in\{\mathrm{reg},\mathrm{smem},\mathrm{tmem}\},\label{eq:storage}
\end{gather}
\yp{where $c_{\mathrm{row}}$ is per-row compute, $N_{\mathrm{load}}$ counts the loads of $s_{\mathrm{ld}}$ bytes in flight per lane, $C_k$ is an SM's capacity of storage $k$, and $d_{g,k}$ is the bytes of storage $k$ held by operator $g$ (host or symbiont), so the register, SMEM, and TMEM terms of Eq.~\eqref{eq:row-rate} are the symbiont's $d_{\mathrm{sym},k}$.}
\yp{The two paradigms differ only in $\oplus$: CTA-parallel execution lets each operator hold all of $C_k$ in turn ($\max$), whereas warp-parallel splits it ($+$).}
\vspace{-2mm}
\begin{itemize}[leftmargin=*,label=-]
    \item \emph{CTA-parallel reuse ($d_{\mathrm{sym},k}\le C_k$).} The symbiont reuses the host's full storage envelope (\autoref{fig:intra}a): lane splitting raises $N_{\mathrm{lane}}$ when narrow rows underutilize warp lanes (4.0$\times$ at $D=128$); register prefetching raises $N_{\mathrm{load}}$ once rows saturate all lanes (2.1$\times$ and 1.59$\times$ at $D=512, 1536$); and once registers cap $N_{\mathrm{load}}$, a TMA ring buffers whole rows in SMEM ($d_{\mathrm{smem}}$) without register overhead (1.14$\times$ at $D=3072$).
    \vspace{-2mm}
    \item \emph{Warp-parallel partitioning ($d_{\mathrm{sym},k}\le C_k-d_{\mathrm{host},k}$).} For registers (\autoref{fig:intra}b), \system{} reallocates registers beyond the GEMM's accumulators to the symbiont without host spills, eliminating symbiont spills below 48 registers and accelerating it up to 2.0$\times$ at 112. For SMEM (\autoref{fig:intra}c), trimming surplus GEMM pipeline stages supplies capacity to the TMA ring: removing the sixth stage speeds the symbiont by 1.26$\times$ with zero GEMM penalty, whereas deeper cuts expose GEMM latency until both trade off equally at two stages (2.5$\times$). For TMEM, the symbiont takes columns from the host, adding $d_{\mathrm{tmem}}$ to its bytes in flight.
\end{itemize}

\subsubsection{Dynamic Warp Specialization of Two Operators}\label{sec:intra-partition}\label{sec:design-warp}
Under warp-parallel execution, a static warp partition turns whichever operator finishes later into the CTA straggler while idling the other's warps (Observation~2), giving $T_{\mathrm{CTA}}=\max(T_{\mathrm{host}},T_{\mathrm{sym}})$. 
\system{} thus specializes warps dynamically, reassigning warps to the straggler whenever they fall idle.

\noindent\textbf{Modeling}. When the host completes its tiles, its $N_{\mathrm{host}}$ freed warps join the $N_{\mathrm{sym}}$ symbiont warps to process remaining rows from a shared queue:
\begin{equation}
T_{\mathrm{CTA}}=T_{\mathrm{host}}+\bigl(T_{\mathrm{sym}}-T_{\mathrm{host}}\bigr)^{+}\,\frac{t_{\mathrm{row}}(N_{\mathrm{sym}}+N_{\mathrm{host}})}{t_{\mathrm{row}}(N_{\mathrm{sym}})},
\label{eq:partition}
\end{equation}
where $t_{\mathrm{row}}(N)$ is the per-row time of Eq.~\eqref{eq:row-rate} with $N$ warps and $T_{\mathrm{sym}}=W_{\mathrm{sym}}\,t_{\mathrm{row}}(N_{\mathrm{sym}})$ is the symbiont's time for $W_{\mathrm{sym}}$ rows on $N_{\mathrm{sym}}$ warps. Dynamic reallocation thus scales any exposed tail by $t_{\mathrm{row}}(N_{\mathrm{sym}}{+}N_{\mathrm{host}})/t_{\mathrm{row}}(N_{\mathrm{sym}})$. For example (\autoref{fig:intra}b), expanding the symbiont from 3 to $\sim$11 warps cuts its exposed tail to 0.30$\times$, reducing symbiont-straggler execution time to 0.56$\times$ while leaving hidden cases at 0.98$\times$. At 11 warps, higher memory load $\eta$ shifts the symbiont into the bandwidth-bound regime, diminishing register sensitivity: from 48 to 64 registers, 11 warps gain only 1.7\%, versus 25\% for 3 warps.

\subsubsection{\texorpdfstring{\yp{Modeling Co-Residence Contention}}{Modeling Co-Residence Contention}}\label{sec:intra-contend}
Even with storage (\S\ref{sec:intra-exploit}) and warps (\S\ref{sec:intra-partition}) allocated, sharing an SM slows both operators, but unevenly, \yp{as they tolerate contention differently. At the warp schedulers, for instance, each delayed cycle adds to the symbiont's chains of short, dependent instructions, whereas each matrix instruction of the host occupies the tensor cores for multiple cycles and better absorbs the delay. In \autoref{fig:intra}d,} the symbiont \yp{takes 1.5--2.1$\times$ as long}, whereas the host GEMM loses only 3--5\%. How \yp{much} does co-residence perturb each operator?

\noindent\textbf{Modeling}. Each operator pays on its own branch of Eq.~\eqref{eq:rate}, so co-residence \yp{adds three effects to the symbiont's $t_{\mathrm{row}}$ (Eq.~\eqref{eq:row-rate}) but only a single factor to the host}:
\begin{gather}
t'_{\mathrm{row}}=\sum_{v}\frac{q'_v\bigl(\ell_v(\eta)+\Delta_v\bigr)}{d_{\mathrm{sym}}}+\frac{c_{\mathrm{row}}+\yp{\Delta_{\mathrm{disp}}}}{N_{\mathrm{warp}}},\notag\\
\frac{T'_{\mathrm{host}}}{T_{\mathrm{host}}}=1+\varepsilon_0,\qquad \yp{\frac{t'_{\mathrm{row}}}{t_{\mathrm{row}}}=1+\sigma,\qquad \varepsilon_0\ll\sigma,}
\label{eq:coresidence}
\end{gather}
where primes denote co-resident values, \yp{$\Delta_{\mathrm{disp}}$ is a row's total dispatch delay}, $\Delta_v$ the \yp{wait at level $v$ beyond $\ell_v(\eta)$}, and \yp{$\varepsilon_0$ and $\sigma$ the slowdowns of the host and the symbiont. Contention arises at each SM's warp schedulers (\yp{$\Delta_{\mathrm{disp}}$}) and mainly at the L2 shared by all SMs ($\Delta_v$, $q'_v$, and $\varepsilon_0$; \S\ref{sec:design-inter}).} \yp{With $d_{\mathrm{sym}}$ set by storage (\S\ref{sec:intra-exploit}) and $N_{\mathrm{warp}}$ by warps (\S\ref{sec:intra-partition}), Eq.~\eqref{eq:coresidence} thus completes the intra-SM time model of both operators: $T'_{\mathrm{sym}}=W_{\mathrm{sym}}\,t'_{\mathrm{row}}$ and $T'_{\mathrm{host}}$.}

\subsection{Inter-SM: Share, Reuse and Schedule}\label{sec:design-inter}
A holobiont typically executes in waves, each interleaving heterogeneous operations across SMs that share GPU-wide resources such as the L2 cache and global memory bandwidth. We therefore examine it at the inter-SM granularity along three dimensions: thread block scheduling (\S\ref{5.2.1}), cache-resident data coordination (\S\ref{5.2.2}), and workload-aware schedule synthesis (\S\ref{5.2.3}).

\begin{figure*}[t]
    \centering
    \includegraphics[width=\textwidth]{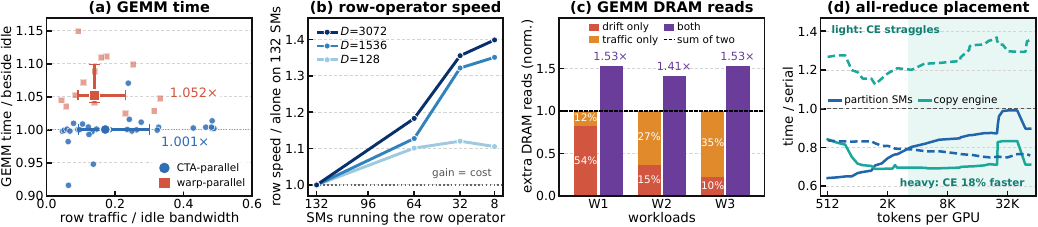}
    \vspace{-6mm}
    \caption{(a) GEMM time beside the row operator alone, versus the row traffic over the GEMM's idle bandwidth. (b) Row-operator speed per SM beside the GEMM over alone on all 132 SMs, versus its SM count. (c) The GEMM's extra DRAM reads under phase drift only, row-operator traffic only, and both, normalized to the sum of the first two. (d) TP4 backward all-reduce on partitioned SMs or the copy engine beside a heavy (solid) and a light (dashed) holobiont, over serial execution.}
    \label{fig:law1}
\end{figure*}

\subsubsection{Software-based Thread Block Scheduling}\label{5.2.1}
Thread block scheduling governs how host and symbiont CTAs are dispatched onto SMs across waves, determining inter-SM resource overlap. \system{} controls \yp{it} via a time-varying SM allocation $x(t)$, assigning $x(t)$ of the $S$ SMs to the symbiont and $1-x(t)$ to the host. How does this allocation affect co-running operators sharing the memory subsystem? 

\noindent\textbf{Modeling}. \yp{By Eq.~\eqref{eq:rate}, the latency-bound symbiont slows with the effective DRAM load $\eta$, the SM-weighted load of the two operators with $\eta_{\mathrm{sym}}\approx S\,d_{\mathrm{sym}}$ and $\eta_{\mathrm{host}}$ (e.g., GEMM $k$-tiles):}
\begin{equation}
\yp{\eta=x\,\eta_{\mathrm{sym}}+(1-x)\,\eta_{\mathrm{host}},\qquad
\ell(\eta)=\ell(0)+\frac{\eta}{B}},
\label{eq:little}
\end{equation}
\yp{where $\eta/B$ is the queueing delay that all SMs' traffic adds at peak DRAM bandwidth $B$, even before saturation. Each SM's speed relative to running alone, $s_{\mathrm{sym}}(x)=\ell(\eta_{\mathrm{sym}})/\ell(\eta)$ on the symbiont and $s_{\mathrm{host}}(x)$ on the host, follows from Eq.~\eqref{eq:rate}.}

Because the two operators lie on opposite branches of Eq.~\eqref{eq:rate}, the resulting shift in \yp{load} $\eta$ affects them asymmetrically. A host operator typically employs a multistage pipeline~\cite{thakkar2023cutlass} to hide memory latency and thus falls onto the compute branch $1/c_i$, leaving its per-SM rate nearly unaffected ($s_{\mathrm{host}}(x) \approx 1$). As shown in \autoref{fig:law1}a, under CTA-parallel execution the GEMM slows by only 0.1\% (median) while the symbiont uses up to 49\% of the host's idle DRAM bandwidth; warp-parallel instead co-locates both operators per SM and adds intra-SM contention (\S\ref{sec:intra-contend}), raising the slowdown to \yp{3--5\%}. Conversely, ceding $(1-x)S$ SMs replaces that share of the symbiont's load with the host's. \yp{When the host loads DRAM less ($\eta_{\mathrm{host}}<\eta_{\mathrm{sym}}$), both $\eta$ and $\ell(\eta)$ drop, speeding up each symbiont SM by $s_{\mathrm{sym}}(x)=1.10$--$1.40\times$ on at most half the SMs (\autoref{fig:law1}b).} Software thread block scheduling thus converts the DRAM bandwidth left idle by the host into higher per-SM throughput for the symbiont with negligible impact on the host.

\subsubsection{Coordinating Cache-Hit Access Across Operators}\label{5.2.2}
Beyond instantaneous bandwidth sharing, interleaved waves leave persistent state in the caches shared across SMs (e.g., L2).
Concurrent host CTAs rely on this resident state to reuse common operand tiles (e.g., GEMM panels or attention K/V blocks) instead of re-reading from DRAM~\cite{li2017cta}. 
How does interleaving symbiont CTAs to exploit idle DRAM bandwidth affect this inter-CTA cache reuse? 

\noindent\textbf{Modeling}. When the host and symbiont refill a shared cache tier of effective capacity $C$ at rates $r_{\mathrm{host}}$ and $r_{\mathrm{sym}}$, a tile remains reusable by peer CTAs only while their inter-CTA phase skew $\delta$ stays in its residence window $w$:
\begin{equation}
\yp{\delta\le w=\frac{C}{r_{\mathrm{host}}+r_{\mathrm{sym}}},\qquad r_g=x_g\,s_g\,\frac{\eta_g}{\ell(\eta_g)},}
\label{eq:window}
\end{equation}
\yp{where operator $g$ runs on a share $x_g$ of SMs ($x_{\mathrm{sym}}=x$ and $x_{\mathrm{host}}=1-x$ under CTA-parallel execution, both 1 under warp-parallel) at per-SM speed $s_g$ relative to running alone, and $\eta_g/\ell(\eta_g)$ is its standalone throughput (from DRAM for L2).}

Eq.~\eqref{eq:window} directly couples the bandwidth gain of \S\ref{5.2.1} to cache pressure: \yp{when the bytes refilled during one tile time $\tau$ fit ($(r_{\mathrm{host}}+r_{\mathrm{sym}})\,\tau\le C$)}, the skew tolerance \yp{is at least} a full tile, whereas when \yp{they overflow} (e.g., large-$K$ GEMMs), the tolerance shrinks to a fraction of a tile and even small skews break reuse. Interleaving symbiont CTAs stresses this inequality from both sides: switching a CTA away from the host induces phase drift that widens $\delta$\yp{, and the resulting re-reads raise $r_{\mathrm{host}}$, while symbiont traffic adds $r_{\mathrm{sym}}$; both shrink $w$.} These two effects thus compound: in \autoref{fig:law1}c, phase drift and symbiont traffic individually add 10--54\% and 12--35\% extra DRAM reads over the GEMM alone, but together reach 1.41--1.53$\times$ their sum. Effective inter-SM execution must therefore balance bandwidth-overlap gains against cache re-read penalties through workload-aware CTA scheduling.

\subsubsection{Workload-Aware Schedule Synthesis}\label{5.2.3}\label{sec:design-model}
The preceding analyses quantify the effects of co-execution within and across SMs in isolation. How do they compose into the completion time of a candidate $(m,\theta)$ over an entire workload (Eq.~\eqref{eq:problem})? \system{} models the wave-by-wave execution across the $S$ SMs as a state machine. 

\noindent\textbf{Modeling}. The role of SM $j$ determines the rates at which it advances each operator, relative to running alone \yp{under $\theta$}:
\begin{equation}
\bigl(\dot p^{\mathrm{host}}_j,\ \dot p^{\mathrm{sym}}_j\bigr)=
\begin{cases}
\bigl(s_{\mathrm{host}}(x),\ 0\bigr), & \text{host only},\\
\bigl(0,\ s_{\mathrm{sym}}(x)\bigr), & \text{symbiont only},\\
\bigl(\tfrac{1}{1+\varepsilon_0},\ \tfrac{1}{1+\sigma}\bigr), & \text{co-resident},\\
(0,\ 0), & \text{idle},
\end{cases}
\label{eq:timeline-rate}
\end{equation}
\yp{where $s_g$ follows from Eq.~\eqref{eq:little} and the co-resident rates from Eq.~\eqref{eq:coresidence}. At unit rate, a host tile takes $\tau$ and a symbiont row $t_{\mathrm{row}}$ (Eq.~\eqref{eq:row-rate}). Whenever an SM finishes a tile or a block of rows, the candidate assigns its next role:} a CTA-parallel schedule alternates the SM between the two solo roles, whereas a warp-parallel partition keeps it co-resident \yp{until either operator finishes, after which a remaining symbiont takes all warps} (Eq.~\eqref{eq:partition}). \yp{Each role change updates the SM shares and thus $s_g$ and $w$ (Eqs.~\eqref{eq:little} and~\eqref{eq:window}).} Execution ends when both operators complete, which takes
\begin{equation}
\hat{T}(m,\theta\mid W;\varphi)=\max_{g\in\{\mathrm{host},\mathrm{sym}\}}t_g+\frac{1}{B}\sum_{i}b_i\,\mathbf{1}\bigl[\delta_i>w\bigr],
\label{eq:cta-path}
\end{equation}
where $t_g$ is the time at which operator $g$ completes, the second term charges \yp{the extra re-reads under co-execution}, i.e., the $b_i$ operand bytes of each host tile $i$ whose phase skew $\delta_i$ \yp{newly} exceeds $w$, and $\varphi$ denotes the \yp{calibrated} constants. CTA-parallel schedules \yp{can} thus raise the symbiont's rate ($s_{\mathrm{sym}}>1$) at the cost of phase drift and idle SMs, whereas warp-parallel partitions \yp{avoid drift from role switches} but incur $\varepsilon_0$ and $\sigma$. \system{} selects the candidate that minimizes $\hat{T}$, which provides $T_H(S)$ in \S\ref{sec:design-coarse} and is refined online (\S\ref{sec:design-runtime}).

\subsection{Cross-Device: Backend and Overlap}\label{sec:design-coarse}
Large-scale distributed training commonly employs multiple parallelism strategies (e.g., tensor (TP), context (CP), and data (DP) parallelism), introducing collective operations, such as \texttt{all-reduce} and \texttt{point-to-point} transfers.
Depending on the tensor-movement mechanism, a communication operation $c$ can execute concurrently with a holobiont $H$ as an SM-based kernel using $k$ of $S$ SMs based on different backends (such as NCCL, NVLink SHARP (NVLS)~\cite{klenk2020innetwork, nvidia2022nvswitch}, or GPU-initiated RDMA) or on Copy Engine, which consumes no SM resource and can be issued asynchronously by the CPU~\cite{Syncopate26}.
Accordingly, \system{} models communication as a third parallel dataflow that overlaps with computation.

\noindent\textbf{Modeling}. Computation and communication both compete with running them in sequence:
\begingroup\setlength{\abovedisplayskip}{3pt}\setlength{\belowdisplayskip}{3pt}%
\begin{multline}
T=\min\Bigl\{T_H(S)+T_c,\ \min_{k}\max\bigl(T_H(S-k),\,T_c(k)\bigr),\\
\max\bigl(T_H(S),\,T^{\mathrm{ce}}_c\bigr)\Bigr\},\label{eq:comm}
\end{multline}
\endgroup
where $T_H(S)$ is the holobiont's time on $S$ SMs, and the terms are sequential execution, SM partitioning, and copy-engine offloading. The winner depends on the workload (\autoref{fig:law1}d): for a heavy workload, partitioning slows the holobiont, whereas from about 3K tokens per GPU the holobiont outlasts the copy-engine transfer, so the copy engine hides the communication entirely and wins by 18\%. For a light workload, the transfer outlasts the holobiont and becomes the straggler, at up to 1.4$\times$ the serial time, whereas a few SMs barely slow the holobiont, so partitioning wins. \system{} thus picks the term of Eq.~\eqref{eq:comm} per holobiont and workload.

\section{Implementation}\label{sec:impl}
\noindent\textbf{Source-to-Source Compilation.} \system{} is implemented as a \texttt{torch.compile} backend (about 11.3K lines of Python) that receives the forward and backward computation graphs and requires no change to the model or the training loop. Because the graphs decompose each operator (e.g., SwiGLU) into a chain of primitive nodes, a reassembly pass first regroups these chains into operator nodes annotated with their types and shapes.
On this annotated graph, discovery (\S\ref{4.2}) identifies holobionts across parallel dataflows, the fine-grained tuning (\S\ref{sec:design-kernels}) selects the co-execution paradigm and configuration of each holobiont from a kernel library precompiled from CUTLASS templates, and \system{} rewrites each tuned holobiont back into the graph as a single node. 

\noindent\textbf{Runtime Calibration.}\label{sec:design-runtime}
Since offline profiling cannot cover new models or shifting data distributions, \system{} exploits the recurrence of identical shapes $W$ across Transformer layers and training steps. It takes the model of \S\ref{sec:design-kernels} as a prior over candidates $c=(m,\theta)$ and refines it online from execution times captured during training via Bayesian calibration~\cite{kennedy2001calibration} and horizon-aware expected improvement~\cite{jones1998ego,ryzhov2012kg}:
\begin{gather}
\log T_c = \log \hat{T}(c \mid W; \varphi) + u_{W,m} + \delta_c(W) + \xi_c, \label{eq:calib}\\
N\,\mathrm{EI}_c>\mathrm{EC}_c,\, \mathrm{EI}_c=\mathbb{E}(T^{\ast}{-}T_c)^{+},\, \mathrm{EC}_c=\mathbb{E}(T_c{-}T^{\ast})^{+}, \label{eq:rule}
\end{gather}
where $T_c$ is the measured time of $c$ on $W$, $T^{\ast}$ the incumbent's time (fastest observed), $N$ the remaining recurrences of $W$, and expectations are under the posterior of Eq.~\eqref{eq:calib}. Here $\varphi$ calibrates absolute times and $u_{W,m}$ shifts all candidates of paradigm $m$ on $W$ alike, leaving only $\delta_c(W)$ to reorder them; \system{} learns it from observed candidate differences within each $W$, bucketed across workloads of similar row width, wave count, and $K$. Starting from the model's top pick, \system{} runs the highest-$\mathrm{EI}_c$ unobserved candidate, up to four per workload, only when Eq.~\eqref{eq:rule} holds, i.e., when its expected saving over $N$ recurrences outweighs the expected cost of one slower run, naturally focusing exploration on frequent shapes. Because $c$ spans both paradigms, \system{} also runs the paradigm rejected by Eq.~\eqref{eq:paradigm} under the same rule, avoiding the fixed point of learning only from chosen executions and unifying the calibration of both levels.

\section{Evaluation}\label{sec:eval}

\subsection{Experimental Setup}\label{sec:eval-setup}
\PHB{Platform and Protocols.} 
Unless otherwise noted, experiments are conducted on NVIDIA H100-80GB SXM GPUs (8 GPUs per node via NVLink, 8$\times$400\,Gbps InfiniBand NICs per node) using PyTorch 2.11.0, CUDA 13.0, and NCCL 2.28.9. The portability study (\S\ref{sec:eval-overhead}) additionally uses an NVIDIA A100 and a B300 GPU. 
End-to-end results (\S\ref{sec:eval-e2e}) are measured on 1--4 nodes, depending on model size, while kernel-level evaluations (\S\ref{sec:eval-holobiont}) run on a single GPU. For distributed training, we consider three communication backends: two SM-based ones, NCCL and NVLS, and one SM-free backend, the copy engine.
We integrate \system{} into Megatron-LM~\cite{Shoeybi2019MegatronLM} (Megatron-Core 0.18.0) as a \texttt{torch.compile} backend, which captures the computation graphs and replaces the discovered holobionts with co-execution kernels.
After compilation, \system{} groups 71--90\% of the kernels in each layer into holobionts across the evaluated UMMs, and varies this coverage to quantify its effect (\S\ref{sec:eval-ablation}).
For a fair comparison, we provide every baseline with the holobionts identified by \system{}, ensuring all systems co-execute the same kernel pairs and differ only in how each pair runs.
All systems use the same training settings (parallel configuration and data distribution) and reach matching training losses. 
We average 50 iterations after a 10-iteration warm-up.

\begin{table}[t]
\centering\footnotesize
\caption{Architectural details of the UMMs evaluated.}
\label{tab:models}
\vspace{-4mm}
\setlength{\tabcolsep}{2.5pt}
\begin{adjustbox}{max width=\columnwidth}
\begin{tabular}{@{}lllcccc@{}}
\toprule
\textbf{Model} & \textbf{Arch.} & \textbf{Parallel Streams} & \textbf{\#Params} & \textbf{\#Layers} & \textbf{Hidden} & \textbf{Q/KV Heads} \\
\midrule
QwenImage~\cite{wu2025qwenimage}      & MMDiT      & text\,/\,image latents          & 20B                          & 60 & 3072 & 24/24 \\
UniVideo~\cite{wei2025univideo}       & MMDiT      & MLLM\,/\,video    & 13B       & 60 & 3072 & 24/24 \\
Cosmos3-Edge~\cite{nvidia2026cosmos3} & MoT        & reasoner\,/\,generator          & 4B       & 28 & 2048 & 16/8 \\
Cosmos3-Nano~\cite{nvidia2026cosmos3} & MoT        & reasoner\,/\,generator          & 16B        & 36 & 4096 & 32/8 \\
Cosmos3-Super~\cite{nvidia2026cosmos3}& MoT        & reasoner\,/\,generator          & 64B      & 64 & 5120 & 64/8 \\
\bottomrule
\end{tabular}
\end{adjustbox}
\end{table}

\begin{table}[t]
\centering\footnotesize
\caption{List of UMM training tasks. Token counts per sample of the understanding (Und.) and generation (Gen.) streams in UMMs, with a representative public dataset for each task.}
\label{tab:workloads}
\vspace{-1.5mm}
\setlength{\tabcolsep}{4pt}
\begin{adjustbox}{max width=\columnwidth}
\begin{tabular}{@{}cllll@{}}
\toprule
\textbf{\#} & \textbf{Task Name} & \textbf{Und. Tokens} & \textbf{Gen. Tokens} & \textbf{Dataset} \\
\midrule
1 & Text-to-Image (T2I)        & 59--2,048  & 900--1,590     & COYO-700M~\cite{coyo700m} \\
2 & Image-to-Image (I2I)-Edit & 336--2,766 & 1,860--4,680   & ImgEdit~\cite{imgedit} \\
3 & Text-to-Video (T2V)        & 94--2,043  & 900--51,480    & Panda-70M~\cite{panda70m} \\
4 & Image-to-Video (I2V)        & 384--2,438 & 930--52,470    & DROID~\cite{droid} \\
5 & Multi-Identity (Multi-ID)   & 575--3,506 & 2,700--58,830  & OpenS2V-5M~\cite{opens2v} \\
6 & Video-to-Video (V2V)-Edit   & 383--10,041 & 1,800--111,300 & Se\~norita-2M~\cite{senorita2m} \\
\bottomrule
\end{tabular}
\end{adjustbox}
\end{table}

\begin{figure*}[t]
    \centering
    \includegraphics[width=\textwidth]{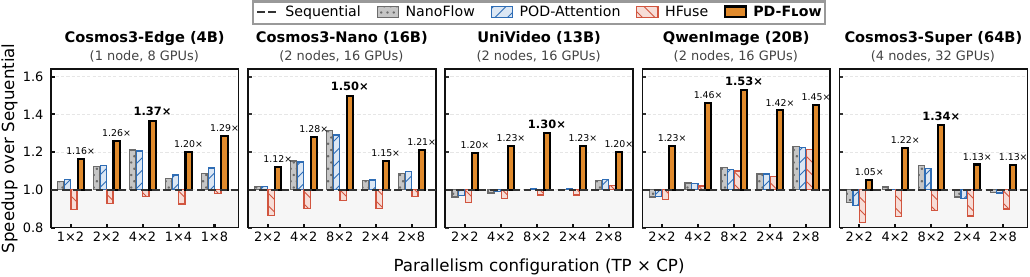}
    \vspace{-7mm}
    \caption{\textbf{End-to-end training speedup} over five popular UMMs under different TP $\times$ CP configurations (the remaining GPUs of each setup form DP replicas). Bars below the dashed lines indicate slowdowns relative to sequential execution.}
    \label{fig:e2e}
\end{figure*}

\PHB{Models and Workloads.} 
To evaluate training performance under realistic conditions, we consider five popular UMMs: three using a Mixture-of-Transformers (MoT) architecture, namely \textbf{Cosmos3-Edge} (4B), \textbf{Cosmos3-Nano} (16B), and \textbf{Cosmos3-Super} (64B)~\cite{nvidia2026cosmos3}, and two using MMDiT, namely \textbf{QwenImage} (20B)~\cite{wu2025qwenimage} and \textbf{UniVideo} (13B)~\cite{wei2025univideo}. Architectural details are summarized in~\autoref{tab:models}. We follow the training recipes of these models and train on six tasks with the task proportions of their training data (see~\autoref{tab:workloads}).

\PHB{Baselines.} We compare \system{} with four baselines spanning different granularities of kernel concurrency: \textbf{Sequential} runs the two kernels back-to-back with well-tuned kernels (cuBLAS for the GEMM, Transformer Engine for row-wise operators) for end-to-end evaluation (\S\ref{sec:eval-e2e}), and with standalone CUTLASS 4.5.2 kernels for holobiont-level evaluation (\S\ref{sec:eval-holobiont}); \textbf{NanoFlow}~\cite{nanoflow} represents kernel-parallel execution by launching the two kernels on separate CUDA streams; \textbf{POD-Attention}~\cite{POD:ASPLOS:2025} represents CTA-parallel execution by fusing the two operators and applying CTA scheduling that interleaves their CTAs according to their workload ratio; and \textbf{HFuse}~\cite{HFUSE:CGO:2022} represents warp-parallel execution by statically partitioning warps and registers between the two operators. 
The three co-execution baselines and \system{} are implemented with the same CUTLASS 4.5.2 kernels. 

\subsection{Overall Performance}\label{sec:eval-e2e}

\autoref{fig:e2e} presents end-to-end speedups relative to sequential execution (normalized to 1$\times$) under various parallel configurations. \system{} outperforms all baselines across models and configurations.
\yp{Its advantage generally grows with TP, reaching up to \textbf{1.53$\times$} over Sequential and \textbf{1.41$\times$} over NanoFlow and POD-Attention on QwenImage (at TP8 and TP4, respectively), and \textbf{1.59$\times$} over HFuse on Cosmos3-Nano (TP8).}
This advantage arises from how parallelism reshapes holobiont inputs: TP partitions each GEMM across its weight columns or rows while leaving normalization row operators unchanged, whereas CP partitions both along the sequence dimension.
Hence, the transformations (higher TP) balance the inputs of the two kernels within a holobiont, where baselines may fail to exploit this balance, whereas \system{} leverages fine-grained co-execution to achieve greater gains.

Note that workload variation may reverse the benefits of a static concurrency scheme in some cases. For example, all three baselines perform worse than the sequential execution for Cosmos3-Super with TP2$\times$CP2. This is because TP2 leaves each holobiont dominated by its GEMM, where the overhead of a static concurrency scheme outweighs its gain, which is aligned with the detrimental symbioses described in Observation~2 (\S\ref{sec:motivation}).
By selecting the paradigm of each holobiont and tuning its configuration to the workload, \system{} converts the variation into speedups.

\subsection{Kernel-Level Performance}\label{sec:eval-holobiont}
\begin{figure}[t]
    \centering
    \includegraphics[width=0.92\columnwidth]{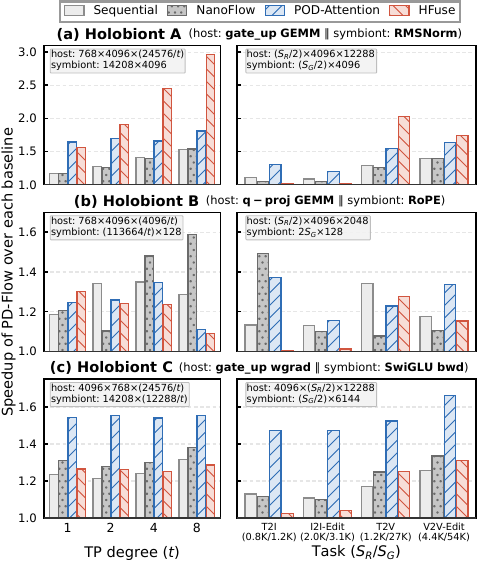}
    \vspace{-2mm}
    \caption{\textbf{Speedup of \system{} on three representative holobionts} along TP degree $t$ (left) and training task (right), where $S_R, S_G$ are understanding and generation token counts (in-panel: kernel shapes).}
    \label{fig:micro}
\end{figure}

To separate the gain of fine-grained co-execution,
we benchmark three representative holobionts from the Cosmos3-Nano training trace~\cite{nvidia2026cosmos3} in isolation, with all systems built on the same CUTLASS kernels so that they differ only in how each pair is co-executed.
Each pair combines an understanding-side projection GEMM with a generation-side row-wise operator from either the forward or backward pass.

\PHM{Performance (\emph{vs.} Baselines).} 
\autoref{fig:micro} presents holobiont performance across varying parallelism configurations (left) and training tasks (right). 
Overall, \system{} outperforms all baselines across holobionts and tensor shapes.
1) \emph{TP Sweeps}. The speedup of \system{} over Sequential on holobiont A (top row) increases from 1.17$\times$ to 1.54$\times$, as TP partitions the host but not the symbiont kernel, thereby reducing their shape disparity and bringing their workloads closer to balance. In contrast, RoPE and SwiGLU operate independently on each head and channel, respectively, so TP scales both kernels of holobionts B and C (middle and bottom rows) proportionally and preserves their workload ratio. Thus, \system{} achieves relatively stable speedups. 
2) \emph{Task Sweeps}. Image-related tasks (i.e., T2I and I2I-Edit) involve approximately 1.5$\times$ more generation than understanding tokens, leaving each holobiont GEMM-dominated with speedups of 1.09--1.13$\times$, whereas video-related tasks (i.e., T2V and V2V-Edit) involve 12--22$\times$ more generation, shifting the row operator toward balance and raising the speedup to 1.17--1.39$\times$.

\PHM{Performance (\emph{vs.} Coding Agents).} 
Recent coding agents can produce high-performance GPU kernels~\cite{KernelBench25}. To assess how effectively they optimize holobionts, we select three popular coding agents, randomly sample three additional holobionts from the training traces of Cosmos3~\cite{nvidia2026cosmos3} and UniVideo~\cite{wei2025univideo}, and report, for each agent, the final speedup of its kernel over sequential execution, the time to reach it, the output tokens, and the cost. 
\autoref{tab:agent-skill} shows that \system{} outperforms existing coding agents across all selected holobionts. Among these agents, Claude Code (with Opus 5.5) achieves the best performance on two of the three holobionts, while Codex (with GPT-6.1-sol) attains one.

To understand whether the modeling insights in \S\ref{sec:design-kernels} can provide actionable guidance for coding agents, we distill them into a skill, reported in the second subcolumn of~\mbox{\autoref{tab:agent-skill}}. The skill improves agent-generated kernels in eight of nine cases and reduces the time to reach the final speedup, the output tokens, and the cost in every case. \system{} thus gives coding agents a clear optimization direction and reusable guidance for concurrent kernel execution.

\begin{table}[t]
\centering\footnotesize
\caption{\textbf{Coding-agent evaluation} with the AKO4ALL harness~\cite{ako2026}: speedup, time to reach, output tokens, and cost ``without/with'' the \system{} skill (medians of 3 runs, \mbox{90-min}/300-call budget).}
\vspace{-1.5mm}
\label{tab:agent-skill}
\setlength{\tabcolsep}{3pt}
\renewcommand{\arraystretch}{0.96}
\begin{adjustbox}{max width=\columnwidth}
\begin{tabular}{@{}lcccc@{}}
\toprule
\textbf{Agent (Model)} & \textbf{Speedup} & \textbf{Time (min)} & \textbf{Tokens} & \textbf{Cost (\$)} \\
\midrule
\multicolumn{3}{@{}>{\columncolor{holobiontgray}[0pt][\tabcolsep]}l}{host: \textbf{dgrad GEMM} $\parallel$ symbiont: \textbf{RoPE bwd}} & \multicolumn{2}{>{\columncolor{holobiontgray}[\tabcolsep][0pt]}r@{}}{\system{}: \textbf{1.42$\times$}} \\
Claude Code {\scriptsize\textcolor{gray}{(Opus 5.5)}} & 1.29$\times$/\underline{1.33$\times$} & 10.2/\underline{8.6}  & 64.7k/\underline{51.9k}  & 3.25/\underline{2.48} \\
Codex {\scriptsize\textcolor{gray}{(GPT-6.1-sol)}}      & 1.19$\times$/\underline{1.30$\times$} & 21.1/\underline{8.6}  & 11.6k/\underline{9.4k}   & 0.96/\underline{0.73} \\
DeepSeek {\scriptsize\textcolor{gray}{(V4-Pro)}}        & 1.19$\times$/\underline{1.28$\times$} & 8.2/\underline{5.9}   & 109.2k/\underline{44.5k} & 0.48/\underline{0.20} \\
\midrule
\multicolumn{3}{@{}>{\columncolor{holobiontgray}[0pt][\tabcolsep]}l}{host: \textbf{projection GEMM} $\parallel$ symbiont: \textbf{LayerNorm}} & \multicolumn{2}{>{\columncolor{holobiontgray}[\tabcolsep][0pt]}r@{}}{\system{}: \textbf{1.24$\times$}} \\
Claude Code {\scriptsize\textcolor{gray}{(Opus 5.5)}} & 1.19$\times$/\underline{1.20$\times$} & 17.7/\underline{12.1} & 68.3k/\underline{61.9k}  & 3.10/\underline{3.02} \\
Codex {\scriptsize\textcolor{gray}{(GPT-6.1-sol)}}      & \underline{1.23$\times$}/1.20$\times$ & 18.9/\underline{15.4} & 85.0k/\underline{46.8k}  & 2.41/\underline{1.20} \\
DeepSeek {\scriptsize\textcolor{gray}{(V4-Pro)}}        & 1.05$\times$/\underline{1.14$\times$} & 13.4/\underline{11.5} & 116.6k/\underline{91.7k} & 0.58/\underline{0.42} \\
\midrule
\multicolumn{3}{@{}>{\columncolor{holobiontgray}[0pt][\tabcolsep]}l}{host: \textbf{wgrad GEMM} $\parallel$ symbiont: \textbf{SwiGLU bwd}} & \multicolumn{2}{>{\columncolor{holobiontgray}[\tabcolsep][0pt]}r@{}}{\system{}: \textbf{1.42$\times$}} \\
Claude Code {\scriptsize\textcolor{gray}{(Opus 5.5)}} & 1.30$\times$/\underline{1.32$\times$} & 17.1/\underline{6.4}  & 57.0k/\underline{29.6k}  & 2.94/\underline{1.79} \\
Codex {\scriptsize\textcolor{gray}{(GPT-6.1-sol)}}      & 1.27$\times$/\underline{1.30$\times$} & 34.7/\underline{9.7}  & 48.6k/\underline{13.7k}  & 1.94/\underline{1.78} \\
DeepSeek {\scriptsize\textcolor{gray}{(V4-Pro)}}        & 1.16$\times$/\underline{1.31$\times$} & 15.9/\underline{6.6}  & 111.6k/\underline{76.0k} & 0.55/\underline{0.34} \\
\bottomrule
\end{tabular}
\end{adjustbox}
\end{table}

\subsection{Ablation Study}\label{sec:eval-ablation}
To understand the sources of \system{}'s gains, we ablate its design along three dimensions: discovery coverage, co-execution adaptivity, and communication overlap.

\begin{figure}[t]
    \centering
    \newlength{\ablationpanelheight}
    \settoheight{\ablationpanelheight}{\includegraphics[width=0.48\columnwidth]{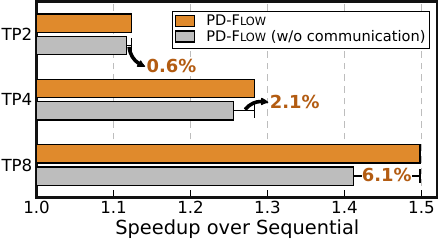}}
    \begin{subfigure}[b]{0.48\columnwidth}
        \centering
        \includegraphics[height=\ablationpanelheight]{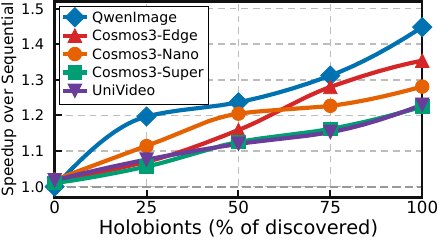}
        \vspace{-5mm}
        \caption{Discovery coverage.}
        \label{fig:discovery-coverage}
    \end{subfigure}\hspace{0.01\columnwidth}%
    \setcounter{subfigure}{2}%
    \begin{subfigure}[b]{0.48\columnwidth}
        \centering
        \includegraphics[width=\linewidth]{fig-comm}
        \vspace{-5mm}
        \caption{Communication overlap.}
        \label{fig:comm}
    \end{subfigure}
    \par
    \setcounter{subfigure}{1}%
    \begin{subfigure}[b]{0.96\columnwidth}
        \centering
        \includegraphics[width=\linewidth]{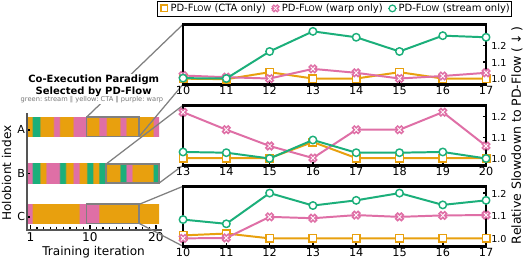}
        \vspace{-5mm}
        \caption{Co-execution adaptivity.}
        \label{fig:adaptive}
    \end{subfigure}
    \setcounter{subfigure}{3}%
    \vspace{-3mm}
    \caption{\textbf{Ablation study.} (a) Speedup (TP4$\times$CP2) vs.\ discovered holobiont coverage. (b) Selected paradigms over 20 training steps of Cosmos3-Nano for the three holobionts in~\autoref{fig:micro} (left) and single-paradigm zoom-ins (right). (c) Cosmos3-Nano training speedups on two nodes (with CP2).}
    \label{fig:ablation}
\end{figure}

\PHM{Discovery Coverage.} To evaluate the holobiont discovery of \system{}, which maximizes the number of holobionts (\S\ref{4.2}), we co-execute only part of the discovered holobionts and run the rest sequentially.
\autoref{fig:ablation}(\subref{fig:discovery-coverage}) shows the resulting speedup over Sequential on each model under TP4$\times$CP2.
The speedup increases monotonically as more holobionts are co-executed, reaching 1.22--1.45$\times$ with all of them, and the last quarter of holobionts alone still contributes 4.4--10.4\%.
Since each additional holobiont further shortens the iteration in this experiment, discovery aims to capture as many holobionts as possible, which motivates its depth-first search over a greedy selection whose early merges may block later candidates.

\PHM{Co-execution Adaptivity.} To isolate the effect of its adaptive co-execution scheme selection, we restrict it to a single concurrency paradigm (i.e., kernel-, CTA-, or warp-parallel) while continuing to tune the configuration within that paradigm at each iteration. \autoref{fig:ablation}(\subref{fig:adaptive}) shows the results for three holobionts. As the workload changes, the optimal co-execution paradigm shifts 3--15 times per holobiont.
No single paradigm is always optimal: while each restricted variant identifies the best configuration within its assigned paradigm, it trails \system{} by up to 1.07--1.35$\times$ when another paradigm better suits the workload.
Moreover, because the optimal paradigm varies across holobionts, fixing one paradigm per holobiont remains up to 1.09$\times$ slower than \system{}.

\PHM{Communication Overlap.} To evaluate \system{}’s modeling of cross-device communication\footnote{We focus on collective primitives for TP \texttt{all-reduce} and \texttt{point-to-point} for key/value exchange in CP ring attention.}, we use~\autoref{fig:ablation}(\subref{fig:comm}) to break down its speedup over Sequential on Cosmos3-Nano as the TP degree increases. 
Disabling communication overlap reduces the speedup by 0.6\%, 2.1\%, and 6.1\% at TP2, TP4, and TP8, respectively. 
Higher TP degrees introduce more communication, whose cost does not shrink with per-GPU computation, so communication overlap matters more at larger scales. 

\subsection{Complexity and Scalability}\label{sec:eval-overhead}
We evaluate \system{}'s online decision pipeline (\S\ref{sec:design-runtime}) in terms of per-iteration overhead and calibration accuracy on unseen GPUs and unseen workload shapes.

\begin{figure}[t!]
    \centering
    \includegraphics[width=\columnwidth]{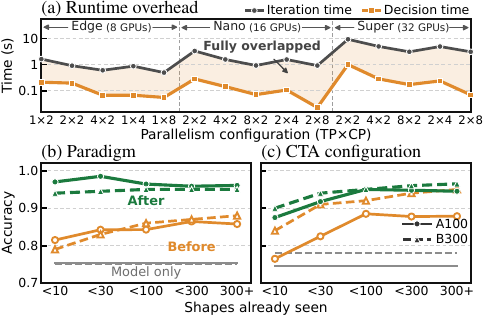}
    \vspace{-6mm}
    \caption{\textbf{Runtime overhead and accuracy of \system{}.} (a) Per-iteration decision vs.\ training time. (b, c) A100 and B300 accuracy (H100 init.) vs.\ seen shapes: \emph{Model only} (uncalibrated), \emph{Before} (prior-calibrated), and \emph{After} (post-timing).}
    \label{fig:decision}
\end{figure}

\YPHM{Runtime Overhead.}
\autoref{fig:decision}(a) compares the time \system{} takes to determine all holobionts for an iteration with the corresponding iteration time across the layouts in~\autoref{fig:e2e}. 
The decision time remains below the iteration time in every layout and decreases as TP or CP distributes tokens across more GPUs.
\system{} prefetches the next iteration from the data loader and determines its holobionts in parallel on the host CPUs while the GPUs execute the current iteration, which hides the runtime overhead.

\YPHM{Scalability on New Hardware.}
To test whether \system{}'s co-execution model, calibrated on one GPU, carries over to other GPUs and to unseen workload shapes,
we port it from the H100 to an A100 and a B300\footnote{On held-out H100 workloads, the model is within 8\% on 92\% of CTA-parallel holobionts and has a 3.7\% median error on warp-parallel ones.}. On each GPU, \system{} reruns hardware microbenchmarks offline ($\sim$2~minutes), such as L2/DRAM load--latency curves and kernel profiling, and then calibrates the model online (\S\ref{sec:impl}).
\autoref{fig:decision}(b, c) shows that the H100 constants alone select the ``optimal'' co-execution paradigm and a configuration within 3\% of the best of 33 candidates for only 75--78\% of the shapes on both GPUs. As the runtime observes more shapes, accuracy on shapes not yet timed rises to 86--95\%, and a shape that has explored its four candidates reaches 94.5--96.5\% on both GPUs once 300 shapes have been seen, showing that \system{} ports across GPUs at low offline cost and adapts to unseen workloads.
\section{Related Work}\label{sec:related}

\noindent\textbf{Fused Kernels.} Most existing fused kernels target operators with data dependencies and fuse them vertically: FlashAttention-3 overlaps the softmax with the matrix multiplications of attention~\cite{shah2024flashattention3}, EVT and CODA fold the operators that consume a GEMM's output into its epilogue~\cite{chen2024evt,guo2026coda}, and Flux and Syncopate fuse data-dependent computation and communication at chunk granularity~\cite{chang2024flux,qiang2026syncopate}. \system{} is orthogonal to these works: once they generate a fused kernel, \system{} further captures it from the computation graph as the host or the symbiont of a holobiont.

\noindent\textbf{Performance Models.} Analytical models predict how fast an operator runs on a GPU from its operational intensity~\cite{williams2009roofline}, its warp-level parallelism~\cite{hong2009analytical}, or the tiles it executes~\cite{mo2026tilesight}, and tensor compilers rank candidate programs with learned or tile-traffic cost models before timing the top ones~\cite{zheng2020ansor,shi2023welder}. All of them target a single operator running alone, and the compilers tune each operator once for a static shape. \system{} can integrate them as the backend for each operator's standalone time, on top of which it models how co-executing operators complement and contend for the on-chip resources within an SM and for the cache hierarchy across SMs (\S\ref{sec:design-kernels}) and corrects this model at runtime with observed timings as shapes change.

\vspace{-6pt}%
\section{Conclusion}
This paper presents \system{}, a compiler and runtime system that co-executes heterogeneous kernels across the parallel dataflows of UMM training. \system{} pairs complementary host and symbiont kernels into holobionts, models co-execution across intra-SM, inter-SM, and cross-device levels, and adapts each holobiont's paradigm and configuration to changing workloads. Integrated into Megatron-LM across five UMMs, \system{} consistently outperforms sequential execution and existing co-execution methods, showing that fine-grained, workload-adaptive co-execution effectively exploits UMM dataflow complementarity. This complementarity also arises beyond UMM training, among concurrent requests in model serving~\cite{AIFlow26,ShaoL26} and co-located jobs in GPU clusters, to which we plan to extend \system{}.

\bibliographystyle{plain}
\bibliography{references}

\end{document}